\documentclass[final,3p,times]{elsarticle}

\usepackage{amsmath,amssymb}
\usepackage{graphicx}
\usepackage{booktabs}
\usepackage[dvipsnames]{xcolor}
\usepackage{microtype}

\usepackage[colorlinks=true,linkcolor=blue!50!black,citecolor=blue!50!black,urlcolor=blue!50!black]{hyperref}

\journal{Computational Materials Science}

\newcommand{\EF}{E_\mathrm{F}}
\newcommand{\Nw}{N_\mathrm{W}}
\newcommand{\HfTe}{Hf$_3$Te$_2$}
\newcommand{\MgTi}{Mg$_5$Ti}
\newcommand{\MgVC}{Mg$_6$VC}

\newcommand{\code}[1]{\texttt{#1}}

\begin{document}

\begin{frontmatter}

\title{auto-MLWFs: an agent skill for automated construction of maximally localized Wannier functions from VASP calculations}

\author[jlu,szlab]{Shengqiao Wang}
\author[tuda]{Fu Li}
\author[jlu]{Jiahao Xie}
\author[jluphys]{Xixiang Zhang}
\author[jlu]{Xin He\corref{cor}}
\ead{xin_he@jlu.edu.cn}
\author[tuda]{Hongbin Zhang}
\author[szlab]{Chen Shen\corref{cor}}
\ead{shenc@szlab.ac.cn}
\author[jlu]{Lijun Zhang}
\cortext[cor]{Corresponding authors.}

\affiliation[jlu]{organization={State Key Laboratory of Integrated Optoelectronics, Key Laboratory of Material Simulation Methods \& Software of MOE, School of Materials Science and Engineering, Jilin University},
  city={Changchun}, postcode={130012}, country={China}}
\affiliation[szlab]{organization={Suzhou Laboratory}, city={Suzhou}, postcode={215123}, country={China}}
\affiliation[tuda]{organization={Institute of Materials Science, Technical University of Darmstadt}, city={Darmstadt}, postcode={64287}, country={Germany}}
\affiliation[jluphys]{organization={College of Physics, Jilin University}, city={Changchun}, postcode={130012}, country={China}}

\begin{abstract}
Maximally localized Wannier functions (MLWFs) are the standard route from density functional theory (DFT) to compact tight-binding Hamiltonians. For entangled bands, however, their construction still hinges on expert choices of trial orbitals and energy windows and on visual inspection of interpolated bands. This makes Wannierization time-consuming for newcomers, laborious even for experienced researchers, and difficult to hand over to the large-language-model agents that increasingly run DFT calculations. We present auto-MLWFs, an agent skill that takes a converged self-consistent VASP calculation to an accepted Wannier90 model. Deterministic scripts select projections from the projected density of states, construct physically motivated initial outer and frozen windows, and judge every model with the local eigenvalue spectrum anchor (LESA), a machine-readable spectral acceptance test. Models that fail are improved by constrained batch Bayesian optimization of the four window edges, with a Gaussian-process surrogate, an expected-improvement acquisition function and constant-liar batching, while known failures are handled by codified recovery rules. A state machine tells the agent what to do next, so that the researcher is consulted only once, about resources and permissions. Tests on three spin--orbit-coupled two-dimensional materials show that the workflow builds accepted Wannier models autonomously, invoking Bayesian window optimization only where the physically motivated initial windows are insufficient.
\end{abstract}


\end{frontmatter}

\section{Introduction}

Maximally localized Wannier functions (MLWFs) \cite{Marzari1997,Souza2001,Marzari2012} turn the Bloch states of a density functional theory (DFT) calculation into a small, real-space tight-binding Hamiltonian. This representation underlies Wannier interpolation of band structures, Berry curvature and anomalous transport \cite{Tsirkin2021}, topological characterization \cite{Wu2018WannierTools} and electron--phonon coupling \cite{Ponce2016EPW}, and it is implemented in the widely used Wannier90 code \cite{Mostofi2014,Pizzi2020}. In many studies the Wannier Hamiltonian is not a by-product but the actual starting point of the physics.

Obtaining a usable Wannier Hamiltonian for entangled bands, however, remains a craft. The researcher must choose trial orbitals for the projections, an outer window that supplies the states for disentanglement, and a frozen window whose states are reproduced exactly \cite{Souza2001}. None of these choices is determined by the DFT calculation alone, and their consequences become visible only after the full chain of projection, disentanglement and localization has been run. The quality of the result is then usually judged by overlaying the interpolated and DFT bands and deciding by eye whether the agreement is good enough. The procedure therefore depends heavily on the experience of the person carrying it out. A newcomer typically needs considerable time and repeated trial and error before obtaining a reliable model, and even an experienced researcher routinely spends extra iterations on adjusting windows for each new material. Because the decisive judgments are visual and seldom recorded, they are also hard to reproduce or to transfer between people and projects.

Several methods remove parts of this manual work. The selected columns of the density matrix (SCDM) method constructs initial projections without user-supplied orbitals \cite{Damle2015SCDM,Damle2018SCDMk} and underpins the automated high-throughput Wannierization of Vitale \textit{et al.} \cite{Vitale2020}. Projectability disentanglement replaces energy windows by a criterion based on the projection of each state onto atomic orbitals \cite{Qiao2023PDWF}. Gresch \textit{et al.} optimized energy windows to minimize band discrepancies in symmetrized tight-binding models \cite{Gresch2018}, Tiwari \textit{et al.} recently optimized projections and windows jointly \cite{Tiwari2026}, and Garrity and Choudhary assessed Wannier Hamiltonians against DFT bands in a high-throughput database \cite{Garrity2021}. Each of these approaches, however, automates only part of the procedure. Trial orbitals, energy windows, optimization targets or acceptance thresholds still have to be specified, tuned or checked by the researcher, and whether a particular model is good enough is in practice still decided by visually comparing interpolated and DFT bands. An end-to-end procedure that takes a standard DFT calculation to a validated Wannier model without expert intervention, and that states explicitly why a model was accepted, is still missing.

The question of who performs this work is also changing. Large-language-model (LLM) agents now plan and execute scientific computations: they run chemistry experiments and tools \cite{Boiko2023,Bran2024}, drive quantum-chemistry \cite{Zou2025ElAgente} and solid-state simulations \cite{Kumar2026ElAgente}, couple atomistic simulations for alloy design \cite{Ghafarollahi2025}, and manage VASP \cite{Kresse1996PRB,Kresse1996CMS} workflows from structure setup to post-processing \cite{Wang2025DREAMS,Liu2025VASPilot,Xia2025VASPAgent}. Domain procedures can also be packaged as agent skills, that is, directories of instructions, scripts and resources that a general-purpose coding agent loads on demand \cite{AnthropicSkills2025}. For relaxations, band structures or densities of states, success can be read from the program output: the calculation either converges or it does not. Wannierization lacks this property. Wannier90 can finish without error and still return a model with spurious bands or even unphysical negative spreads, and whether a model is good enough is precisely the expert judgment described above. An agent without an explicit acceptance rule can only accept a flawed model, iterate without a stopping criterion, or hand the decision back to the researcher. Turning the expert's visual judgment into a quantitative, machine-readable decision, and coupling it with a policy for what to do after a rejection, is therefore the missing piece for delegating Wannierization to agents.

Here we address this problem with auto-MLWFs, an agent skill that takes a converged self-consistent field (SCF) calculation in VASP to an accepted Wannier90 model. Its design rests on three elements. First, every physical and numerical decision is made by deterministic scripts, whereas the agent only follows a state machine that returns the next action, so that the researcher is asked only once, at the start, about computing resources and permissions. Second, projections and initial windows are derived from the electronic structure itself, from the projected density of states and from ranked eigenvalue distances. Third, the quality of every model is judged by the local eigenvalue spectrum anchor (LESA), a spectral acceptance test evaluated in an energy interval that is fixed before any optimization. Models that fail LESA are improved by constrained batch Bayesian optimization of the four window edges, and known failure modes, including unphysical Wannier90 results, are handled by codified recovery rules. We describe these components in Section~\ref{sec:methods} and test the workflow on three spin--orbit-coupled two-dimensional materials in Section~\ref{sec:results}.

\section{Methods}\label{sec:methods}

\subsection{Skill architecture and division of labour}\label{sec:skill}

auto-MLWFs is distributed as an agent skill: a directory containing an instruction file for the agent (\code{SKILL.md}), Python scripts, YAML configuration files and job-script templates. It can be installed into any coding agent that reads such skills; the agent needs shell access to the computing cluster but no additional workflow engine. The design separates two kinds of work. Everything that affects the physics or numerics of the Wannier model, from the choice of projections to the acceptance decision, is performed by deterministic scripts whose rules are documented and configurable. The agent's role is to execute these scripts in the right order, submit and monitor jobs, and communicate with the researcher. It never edits physical parameters by hand.

\begin{figure*}[t]
  \centering
  \includegraphics[width=\textwidth]{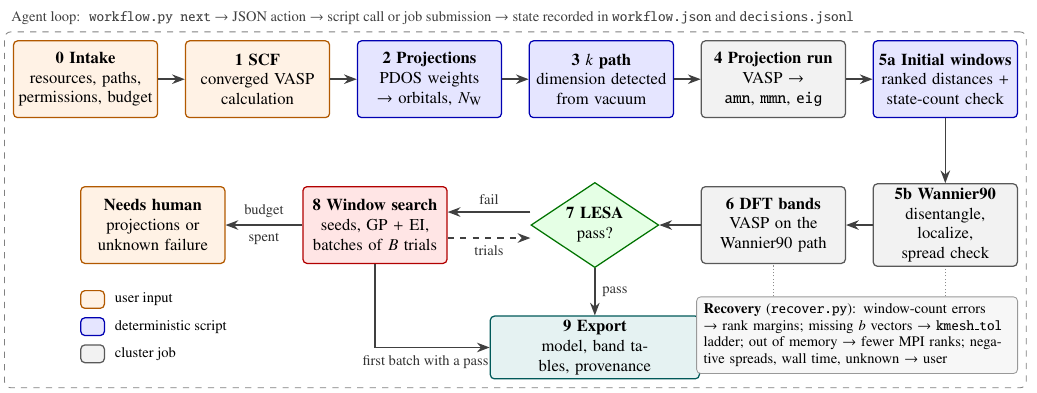}
  \caption{Workflow of auto-MLWFs. After the intake (stage 0), the agent repeatedly asks the state machine for the next action and executes it. Blue boxes are deterministic scripts, grey boxes are cluster jobs, and orange boxes mark the points at which the researcher is involved. Every Wannier90 model, including each optimization trial, is judged by LESA. Known failures are handled by the recovery rules shown at the bottom; anything else is passed to the researcher.}
  \label{fig:workflow}
\end{figure*}

The workflow consists of ten stages (Fig.~\ref{fig:workflow}). At the first stage, the intake, the agent asks the researcher in a single message for everything the remaining stages need: the paths of the VASP and Wannier90 executables, the scheduler partition and account, a memory ceiling for out-of-memory recovery, the budget for window optimization, and whether jobs may be submitted without further confirmation. The answers are stored in a run configuration outside the skill, and from this point the workflow can proceed unattended. A state machine (\code{workflow.py next}) inspects output files, input fingerprints and queued jobs and returns the single next action as a JSON object. The agent carries out this action, which is either a script call or a job submission, and asks again. The state file records job identifiers, SHA-256 fingerprints of all inputs, decisions and recovery attempts; a stage whose inputs change after completion is marked as stale. Existing results are never overwritten: regeneration moves a directory to a hidden backup without its large binary files.

\subsection{Projections, band calculations and energy reference}\label{sec:projections}

Trial orbitals are selected from the projected density of states (PDOS) of the SCF calculation, read with pymatgen \cite{Ong2013pymatgen}. The relevant energy range is defined by the connected manifold of states around the Fermi level $\EF$. The total DOS is first divided into contiguous segments of nonzero density. Each segment is widened on both sides by $\Delta = E_\mathrm{g}/2 + 0.1$~eV, where $E_\mathrm{g}$ is the band gap (zero for metals), overlapping segments are merged, and the merged segment that contains $\EF$ is retained. If $\EF$ still lies in a gap after this widening, as in an insulator with a large gap, the range extends from the bottom of the highest occupied segment to the top of the lowest unoccupied one, so that the valence and conduction manifolds adjacent to the gap are both included. For every element $X$ and angular momentum $l$, the element-resolved PDOS $g_{X,l}(E)$ is integrated over this range $\mathcal{M}$ and normalized by the number of atoms $N_X$ of that element,
\begin{equation}
  w_{X,l} = \frac{1}{N_X}\int_{\mathcal{M}} g_{X,l}(E)\,\mathrm{d}E .
  \label{eq:pdos}
\end{equation}
The channel $(X,l)$ is retained when $w_{X,l} \geq 0.4\,(2l+1)$, i.e.\ 0.4, 1.2, 2.0 and 2.8 for s, p, d and f orbitals, which corresponds to the same threshold per orbital component. The number of Wannier functions follows as $\Nw = \nu \sum_{(X,l)} N_X (2l+1)$, with $\nu=2$ for spinor calculations and $\nu=1$ otherwise. The selection is adopted without review and logged together with a fingerprint of its input; the researcher can override it through a recorded decision.

The band path is generated with VASPKIT \cite{Wang2021VASPKIT}. The dimensionality is detected from the vacuum gaps of the structure: a gap of at least 8~\AA{} along the third lattice vector selects the two-dimensional path, and otherwise the bulk path is used. A non-self-consistent VASP run on the uniform mesh of the SCF calculation writes the projection, overlap and eigenvalue files for Wannier90. Its number of bands is $\max(\Nw, 2N_\mathrm{e})$ rounded up to a multiple of the number of MPI ranks, where $N_\mathrm{e}$ is the number of valence electrons. After Wannier90 has run, the exact list of $k$ points that Wannier90 used for band interpolation is passed to a second non-self-consistent VASP run with the SCF charge density held fixed. The DFT and Wannier spectra are therefore compared point by point on an identical path. All energies are referred to the Fermi level of the SCF calculation, which is stored once and reused by every later stage; the Fermi level printed by the non-self-consistent path calculation is never used.

\subsection{Initial windows}\label{sec:windows}

Let $\varepsilon_{n\mathbf{k}}$ be the eigenvalues on the uniform projection mesh, and let $d_{(r)}(\mathbf{k})$ denote the $r$-th smallest value of $|\varepsilon_{n\mathbf{k}}-\EF|$ at point $\mathbf{k}$. The outer and frozen windows are initially symmetric about $\EF$, $[\EF-W_\mathrm{out},\EF+W_\mathrm{out}]$ and $[\EF-W_\mathrm{fr},\EF+W_\mathrm{fr}]$, with half-widths
\begin{align}
  W_\mathrm{out} &= \max_{\mathbf{k}}\, d_{(\Nw+m_\mathrm{o})}(\mathbf{k}) + \delta, \label{eq:wout}\\
  W_\mathrm{fr}  &= \min\!\Big[\min_{\mathbf{k}}\, d^{\,\mathrm{out}}_{(\Nw-m_\mathrm{f})}(\mathbf{k}),\; W_\mathrm{cap}\Big]. \label{eq:wfr}
\end{align}
Equation~\eqref{eq:wout} makes the outer window just wide enough that every $k$ point contains at least $\Nw+m_\mathrm{o}$ states; the small constant $\delta=10^{-6}$~eV places the edge slightly beyond the determining eigenvalue so that this state is not lost to rounding. In Eq.~\eqref{eq:wfr}, $d^{\,\mathrm{out}}_{(r)}$ is evaluated only over states inside the outer window, and the minimum over $\mathbf{k}$ makes the frozen window as wide as possible while keeping fewer than $\Nw$ states at every $k$ point. The default margins are $m_\mathrm{o}=2$ and $m_\mathrm{f}=1$. The cap $W_\mathrm{cap}$ is 2~eV for metals (band gap at most 0.05~eV) and 4~eV otherwise.

Wannier90 rejects windows in which some $k$ point has fewer than $\Nw$ states in the outer window or more than $\Nw$ states in the frozen window. These conditions are checked on the projection mesh before submission, with the outer edges moved inward and the frozen edges outward by 0.1~meV so that states at an edge or degenerate pairs are counted conservatively. If a count fails, the corresponding margin is raised by one and the windows are recomputed, up to $m_\mathrm{o}=8$ and $m_\mathrm{f}=6$. The initial windows are a physically motivated starting point; whether they produce an acceptable model is decided only by the test described next.

\subsection{Spectral acceptance test (LESA)}\label{sec:lesa}

\paragraph{Fixed assessment interval} The frozen window has two roles. During disentanglement it specifies which states the model must reproduce exactly, and in a band comparison it is the natural choice for the energy range in which errors are counted strictly. If the assessment followed the frozen window of each trial, a candidate with a narrower frozen window would be judged on fewer DFT states than its competitors, and a lower error could simply reflect a smaller target set. auto-MLWFs therefore fixes the assessment interval $[a,b]$ to the initial frozen window of Section~\ref{sec:windows} and keeps it unchanged for the initial model and for every optimization trial, independently of how a trial moves its own frozen edges.

\paragraph{Anchors} The two spectra cannot be compared band by band, because their band indices mean different things. VASP numbers its bands simply in order of increasing energy at each $k$ point, so the $n$-th DFT band is a label of energy order rather than a physically continuous band. The Wannier bands, in contrast, are the eigenvalues of a Hamiltonian built from the selected orbitals and describe a physically defined subspace; there are fewer of them, and the lowest Wannier band need not correspond to any particular DFT band index. LESA therefore identifies, at each path point, a distinctive local sequence of level spacings that both spectra share. Let $\varepsilon_1<\varepsilon_2<\dots$ be the DFT levels at a path point (relative to $\EF$) and $c$ the index of the level closest to $\EF$. The anchor block consists of $M=10$ consecutive levels $D_j=\varepsilon_{s+j}$, $j=0,\dots,M-1$, starting at $s=c-M/2$ and shifted, if necessary, to stay inside the available levels. With the sorted Wannier levels $W_1<W_2<\dots<W_{\Nw}$, a block starting at $t$ is a candidate if
\begin{equation}
  \max_{0\le j<M}\,\big|(D_j-D_0)-(W_{t+j}-W_t)\big| < \tau_\mathrm{a},
  \qquad \tau_\mathrm{a}=10~\mathrm{meV}.
  \label{eq:anchor}
\end{equation}
Subtracting the first level of each block makes the test insensitive to a rigid shift between the two spectra. A path point has a unique anchor if exactly one $t$ satisfies Eq.~\eqref{eq:anchor}, no anchor if none does, and an ambiguous anchor if several do (Fig.~\ref{fig:windows}b). For each unique anchor the offset $\delta_\mathbf{k}=D_0-W_t$ is recorded as a diagnostic; no offset is applied to the energies.

\paragraph{Matching in the assessment interval} Only path points with a unique anchor, $\mathbf{k}\in K_\mathrm{u}$, enter the second step. At each such point, the DFT levels in $[a,b]$ are visited in ascending order, and each is assigned to the closest Wannier level in $[a,b]$ that has not yet been used. The assignment counts as a match if the two energies differ by at most $\tau_\mathrm{w}=80$~meV. The window score is
\begin{equation}
  R = \frac{\sum_{\mathbf{k}\in K_\mathrm{u}} n_\mathrm{match}(\mathbf{k})}{\sum_{\mathbf{k}\in K_\mathrm{u}} n_\mathrm{target}(\mathbf{k})},
  \label{eq:ratio}
\end{equation}
where $n_\mathrm{target}$ counts all DFT levels in $[a,b]$. A model passes LESA only if all criteria of Table~\ref{tab:lesa} are met. If fewer than 95\% of the path points have unique anchors, the matching step is skipped and the model fails, because a meaningful level-by-level comparison is then not possible. The test is written to a JSON summary that the agent reads instead of inspecting a band plot.

\begin{table}[t]
  \centering
  \caption{LESA acceptance criteria (default values). $f$ denotes fractions of path points.}
  \label{tab:lesa}
  \small
  \begin{tabular}{lll}
    \toprule
    Quantity & Definition & Requirement \\
    \midrule
    $f_\mathrm{unique}$ & points with exactly one anchor, Eq.~\eqref{eq:anchor} & $\geq 0.95$ \\
    $f_\mathrm{none}$ & points without anchor & $\leq 0.10$ \\
    $f_\mathrm{ambiguous}$ & points with several anchors & $\leq 0.20$ \\
    $\sigma(\delta_\mathbf{k})$ & standard deviation of anchor offsets & $\leq 0.1$~eV \\
    $R$ & matched fraction in $[a,b]$, Eq.~\eqref{eq:ratio} & $\geq 0.95$ \\
    \midrule
    \multicolumn{3}{l}{Parameters: $M=10$, $\tau_\mathrm{a}=10$~meV, $\tau_\mathrm{w}=80$~meV, $[a,b]$ = initial frozen window.}\\
    \bottomrule
  \end{tabular}
\end{table}

\subsection{Window optimization}\label{sec:bo}

When a physically valid model fails LESA, the projection, overlap and eigenvalue files are reused and only the four window edges $\mathbf{x}=(e^\mathrm{out}_\mathrm{min}, e^\mathrm{out}_\mathrm{max}, e^\mathrm{fr}_\mathrm{min}, e^\mathrm{fr}_\mathrm{max})$ are varied. Each trial therefore costs one Wannier90 run and no further DFT calculation. The projection set is treated as a fixed input of the search, which keeps the search space small and the result interpretable; making the projection choice itself more robust is part of our future work (Section~\ref{sec:discussion}).

\begin{figure*}[t]
  \centering
  \includegraphics[width=\textwidth]{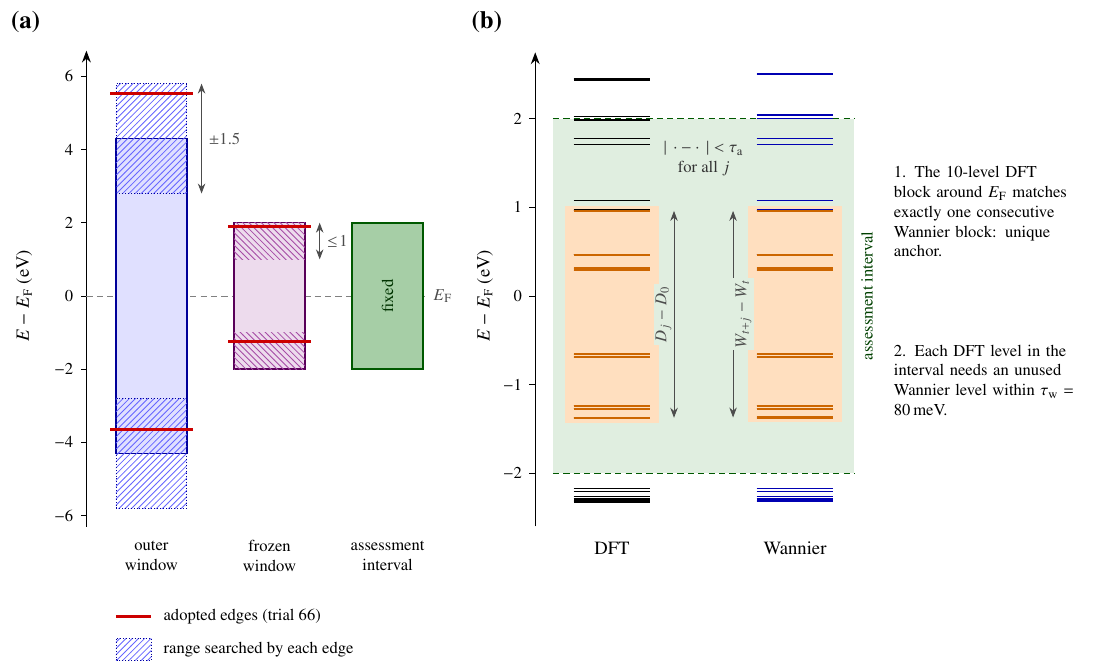}
  \caption{(a) Window parametrization, illustrated with the values of \MgVC{}. The outer window (blue) and frozen window (violet) are initially symmetric about $\EF$; hatched regions show the ranges searched by each edge, Eq.~\eqref{eq:bounds}. The assessment interval (green) equals the initial frozen window and stays fixed for all trials. Red bars mark the edges of the adopted model. (b) LESA anchor at $\Gamma$ for the adopted \MgVC{} model, using the actual eigenvalues. The ten DFT levels around $\EF$ (orange, left) match exactly one block of consecutive Wannier levels (orange, right) within $\tau_\mathrm{a}$ after subtraction of the first level of each block.}
  \label{fig:windows}
\end{figure*}

\paragraph{Search space and constraints} With $(a_0,b_0)$ the initial frozen edges, $w_0=b_0-a_0$, and $w_\mathrm{min}=\min[w_0,\max(0.2~\mathrm{eV},\,w_0/2)]$, the bounds are
\begin{equation}
\begin{aligned}
  e^\mathrm{out}_\mathrm{min} &\in [e^\mathrm{out}_{\mathrm{min},0}-1.5,\; e^\mathrm{out}_{\mathrm{min},0}+1.5], &
  e^\mathrm{out}_\mathrm{max} &\in [e^\mathrm{out}_{\mathrm{max},0}-1.5,\; e^\mathrm{out}_{\mathrm{max},0}+1.5],\\
  e^\mathrm{fr}_\mathrm{min} &\in [a_0,\; \min(a_0+1,\, b_0-w_\mathrm{min})], &
  e^\mathrm{fr}_\mathrm{max} &\in [\max(b_0-1,\, a_0+w_\mathrm{min}),\; b_0],
\end{aligned}
\label{eq:bounds}
\end{equation}
in eV (Fig.~\ref{fig:windows}a). The outer edges may move in both directions, while the frozen window, which starts at the widest safe choice, may only shrink. A candidate is feasible if the windows are ordered and nested, the frozen window contains $\EF$ and is at least $w_\mathrm{min}$ wide, and the state counts of Section~\ref{sec:windows} hold at every point of the projection mesh. Infeasible and duplicate candidates (on a 1~meV grid) are discarded before any calculation.

\paragraph{Objective} The optimizer minimizes a continuous loss that combines band agreement and localization,
\begin{equation}
  L(\mathbf{x}) = \tfrac{1}{2}\,\frac{\eta(\mathbf{x})}{\eta_0} + \tfrac{1}{2}\,\frac{\bar\Omega(\mathbf{x})}{\bar\Omega_0},
  \label{eq:loss}
\end{equation}
where $\bar\Omega$ is the mean quadratic spread of the Wannier functions and the subscript 0 refers to the initial model (with floors of 1~meV and $10^{-3}$~\AA$^2$). The band error $\eta$ is a weighted root-mean-square deviation over all path points,
\begin{equation}
  \eta^2 = \frac{\sum_{\mathbf{k},i} \omega(\varepsilon_{i\mathbf{k}})\,\big(\tilde\varepsilon_{i\mathbf{k}}-\varepsilon_{i\mathbf{k}}\big)^2}{\sum_{\mathbf{k},i}\omega(\varepsilon_{i\mathbf{k}})},
  \qquad
  \omega(E) = f(E;b)\,\big[1-f(E;a)\big],\quad f(E;c)=\frac{1}{1+e^{(E-c)/\sigma}},
  \label{eq:eta}
\end{equation}
with $\sigma=1$~meV, so that $\omega$ is a smoothed indicator of the fixed interval $[a,b]$. The Wannier partner $\tilde\varepsilon_{i\mathbf{k}}$ of each DFT level is assigned by signed rank: both spectra are split into levels below, within $\pm 5$~meV of, and above $\EF$, and within each group the $r$-th level closest to $\EF$ is paired with the $r$-th level of the other spectrum. A DFT level without a partner contributes an error of 5~eV. Unlike the pass/fail outcome of LESA, $L$ varies smoothly with the window edges and can be modelled by a surrogate. LESA, not $L$, decides when to stop.

\paragraph{Surrogate model} The loss is modelled by a Gaussian process (GP) \cite{Rasmussen2006} as implemented in scikit-optimize \cite{Head2018skopt} and scikit-learn \cite{Pedregosa2011}. The four coordinates are scaled to the unit hypercube and the observed losses are standardized. The covariance is a constant amplitude times an anisotropic Mat\'ern kernel with $\nu=5/2$ plus a white-noise term,
\begin{equation}
  k(\mathbf{x},\mathbf{x}') = \theta_0^2\Big(1+\sqrt{5}\,r+\tfrac{5}{3}r^2\Big)e^{-\sqrt{5}\,r} + \sigma_\mathrm{n}^2\,\delta_{\mathbf{x}\mathbf{x}'},
  \qquad r^2=\sum_{d=1}^{4}\frac{(x_d-x'_d)^2}{\ell_d^2},
  \label{eq:kernel}
\end{equation}
with one length scale $\ell_d\in[0.01,100]$ per window edge and $\theta_0^2\in[0.01,1000]$. The hyperparameters are fitted by maximizing the log marginal likelihood. The Mat\'ern-5/2 kernel assumes a twice-differentiable but not infinitely smooth response, which suits a loss that changes abruptly when a window edge crosses a band, and the individual length scales allow the four edges to differ in importance. The noise term absorbs small non-reproducible variations of the Wannier90 minimization.

\paragraph{Acquisition function and batching} New candidates maximize the expected improvement \cite{Jones1998,Shahriari2016} over the best observed loss $L^*$,
\begin{equation}
  \mathrm{EI}(\mathbf{x}) = \big(L^*-\mu(\mathbf{x})-\xi\big)\,\Phi(z) + s(\mathbf{x})\,\phi(z),
  \qquad z=\frac{L^*-\mu(\mathbf{x})-\xi}{s(\mathbf{x})},
  \label{eq:ei}
\end{equation}
where $\mu$ and $s$ are the GP mean and standard deviation, $\Phi$ and $\phi$ the standard normal distribution and density, and $\xi=0.01$ a small exploration margin. The acquisition function is maximized by evaluating $10^4$ random points and refining the five best with L-BFGS. Because Wannier90 trials run in parallel as a job array, a batch of $B$ points (here $B=10$) is required at once. It is generated with the constant-liar strategy \cite{Ginsbourger2010}: after a point is selected, it is temporarily added to the data with the fictitious loss $L^*$, the GP is refitted, and the next point is selected, which pushes subsequent points away from those already chosen. A pool of $12B$ such points is drawn, infeasible and duplicate points are removed, and the first $B$ remaining points are used. If fewer than $B$ remain, the batch is completed with uniformly sampled feasible windows. Infeasible candidates are not shown to the GP, since they were never evaluated, whereas a Wannier90 run that fails or returns unphysical spreads is entered with the worst loss observed so far.

\paragraph{Seeds and stopping} Before the GP is used, the initial model is reused as the first observation and up to six deterministic perturbations are evaluated: each outer edge moved outward halfway to its bound, both outer edges moved inward halfway, each frozen edge moved inward halfway, and both frozen edges moved inward halfway. Infeasible seeds are skipped. After each batch the trials are scored by LESA. The search stops at the first batch that contains a passing model, and among the passing models of that batch the one with the lowest $L$ is adopted. If the budget (80 evaluations per phase in this work) is exhausted without a pass, a new phase can be started around the best trial, with the bounds enlarged only in the directions in which the best trial reached them; the number of such phases is fixed at the intake. After the last phase the case is passed to the researcher.

\subsection{Failure handling and provenance}\label{sec:recovery}

Failures are classified by matching the logs of the failed stage against a list of known signatures, and only the remedies in Table~\ref{tab:recovery} may be applied without the researcher. Every applied remedy is recorded with its evidence and counted, so that the export shows how many retries each material needed. In addition to checking that Wannier90 finished, every model is tested for physical validity: negative individual spreads, a negative off-diagonal spread $\Omega_\mathrm{OD}$, or overflowing spread values mark the calculation as unphysical. Such a model never reaches LESA. During the initial construction it stops the workflow for review, and during optimization it counts as a failed trial.

\begin{table}[t]
  \centering
  \caption{Failure classes and remedies. ``Automatic'' remedies are applied by the agent without asking the researcher; resubmission still follows the authorization given at the intake.}
  \label{tab:recovery}
  \small
  \begin{tabular}{p{0.30\linewidth}p{0.42\linewidth}p{0.18\linewidth}}
    \toprule
    Signature & Remedy & Handling \\
    \midrule
    too many states in frozen window & $m_\mathrm{f}\to m_\mathrm{f}+1$ (limit 6) & automatic \\
    too few states in outer window & $m_\mathrm{o}\to m_\mathrm{o}+1$ (limit 8) & automatic \\
    not enough $b$ vectors & \code{kmesh\_tol}: $10^{-4}\to2\times10^{-4}\to5\times10^{-4}\to10^{-3}$ & automatic \\
    out of memory & halve MPI ranks, keep allocation & automatic \\
    negative or overflowing spreads & explicit $b$-vector shells & confirmation \\
    wall-time limit & longer wall time & confirmation \\
    unknown failure or limit reached & --- & researcher \\
    \bottomrule
  \end{tabular}
\end{table}

The final stage exports the adopted Hamiltonian, Wannier centres, the Wannier90 input, the DFT and Wannier band tables on the common path and energy reference, the LESA summary, all optimization trials, the computational cost in core-hours, the software versions and the SHA-256 hashes of all scripts. A model that did not pass LESA is exported only if the researcher allowed it at the intake, and it is then marked as such.

\section{Results}\label{sec:results}

\subsection{Test systems}

We tested the workflow on three two-dimensional metals, \HfTe{}, \MgTi{} and \MgVC{}, which had posed difficulties in earlier Wannier calculations. All three are noncollinear calculations with spin--orbit coupling and require between 36 and 66 Wannier functions. The SCF calculations used VASP 6.4.1 \cite{Kresse1996PRB,Kresse1996CMS} with a plane-wave cutoff of 550~eV, an electronic convergence criterion of $10^{-6}$~eV, first-order Methfessel--Paxton smearing of 0.1~eV \cite{Methfessel1989} and $\Gamma$-centred $k$ meshes. Wannier90 3.1.0 allowed up to 3000 iterations each for disentanglement and localization. The window search used batches of $B=10$ trials and a budget of 80 evaluations. Each run started from the SCF directory and was carried out by the agent after a single intake; projections, windows and the $k$ path were selected automatically.

\subsection{Automated construction}

All three runs ended with a model that passed LESA (Table~\ref{tab:results}). For \HfTe{} the physically motivated initial windows were already sufficient, so no window search was started. \MgTi{} and \MgVC{} failed LESA with their initial windows and passed after Bayesian optimization with 10 and 70 window trials, i.e.\ one and seven batches, respectively. In all three runs the researcher was involved only at the intake. Excluding queueing, the cluster jobs of a complete run took between 0.25 and 0.61~h of wall-clock time, and the three runs used 226~core-hours in total.

\begin{table*}[t]
  \centering
  \caption{Summary of the three automated runs. Trials: number of Wannier90 runs in the window search by Bayesian optimization (BO). Unique anchors and matched levels are the LESA results of the adopted model. $\eta$, Eq.~\eqref{eq:eta}, is given before~$\to$~after the window search. Run time is the summed wall-clock time of all cluster jobs, counting the parallel trials of one batch once and excluding queueing; core-hours cover all post-SCF jobs.}
  \label{tab:results}
  \small
  \begin{tabular}{lccccccc}
    \toprule
    Material & Window search (BO) & Trials & Unique anchors & Matched levels & $\eta$ (meV) & Run time (h) & Core-hours \\
    \midrule
    \HfTe{}  & no  & --- & 69/69 & 1048/1048 & 1.40 & 0.31 & 29 \\
    \MgTi{}  & yes & 10  & 64/64 & 1138/1139 & 149.8 $\to$ 1.44 & 0.25 & 55 \\
    \MgVC{}  & yes & 70  & 53/55 & 983/1000  & 78.7 $\to$ 8.56 & 0.61 & 142 \\
    \bottomrule
  \end{tabular}
\end{table*}

\begin{figure*}[t]
  \centering
  \includegraphics[width=0.40\textwidth]{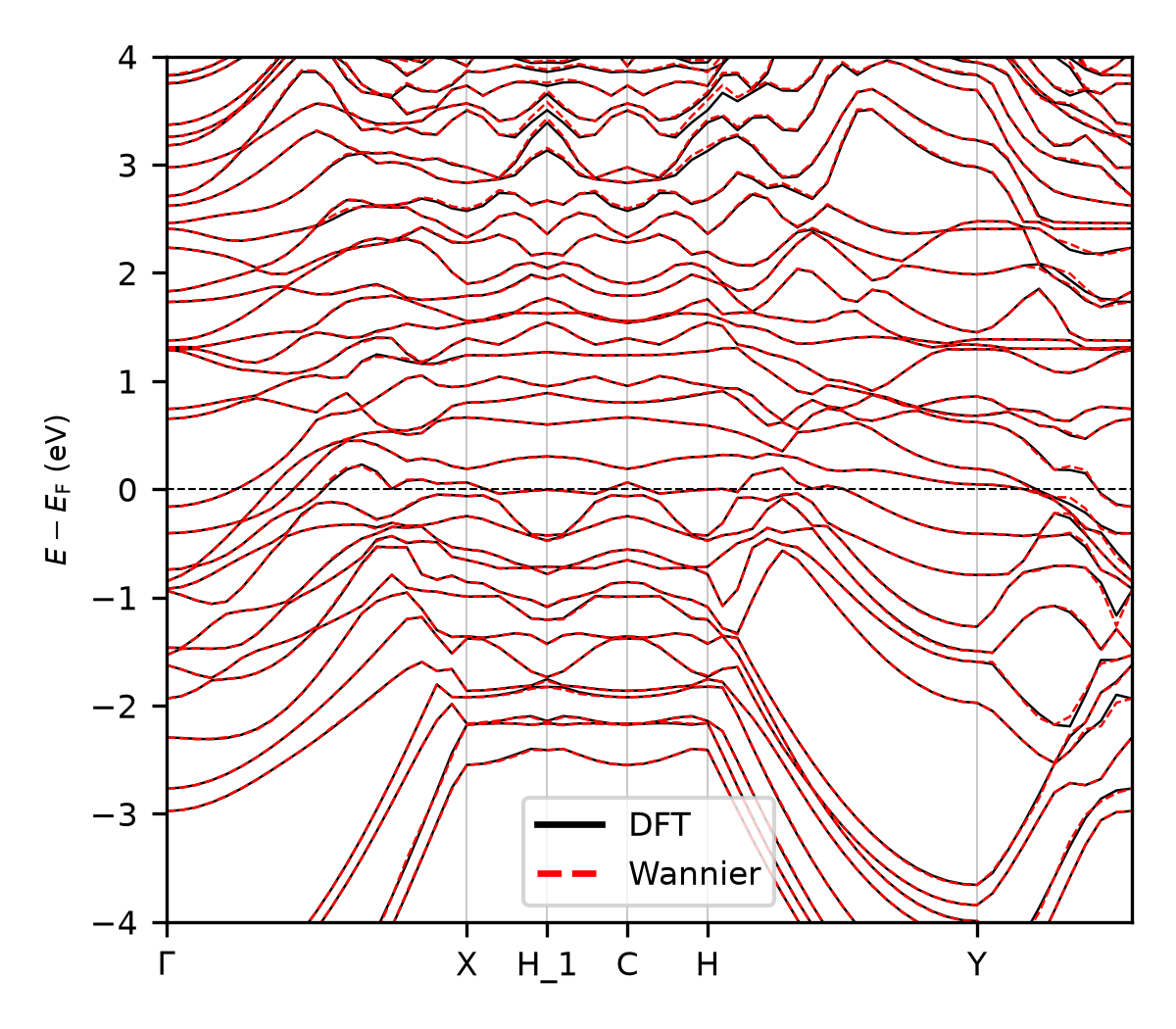}\hspace{4mm}%
  \includegraphics[width=0.40\textwidth]{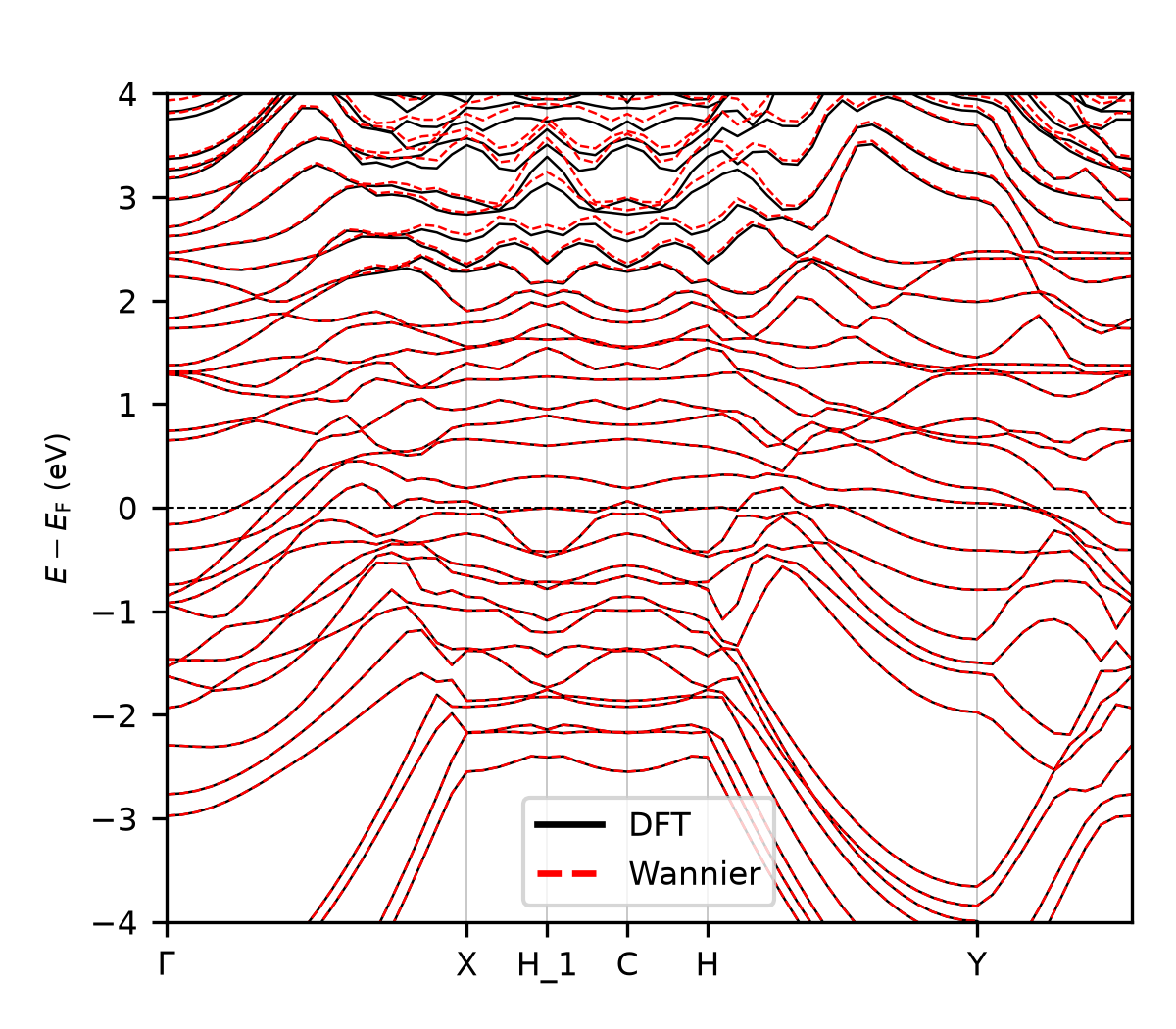}\\[-1mm]
  \makebox[0.40\textwidth]{\small (a) \MgTi{}, initial windows}\hspace{4mm}%
  \makebox[0.40\textwidth]{\small (b) \MgTi{}, after BO}\\[2mm]
  \includegraphics[width=0.40\textwidth]{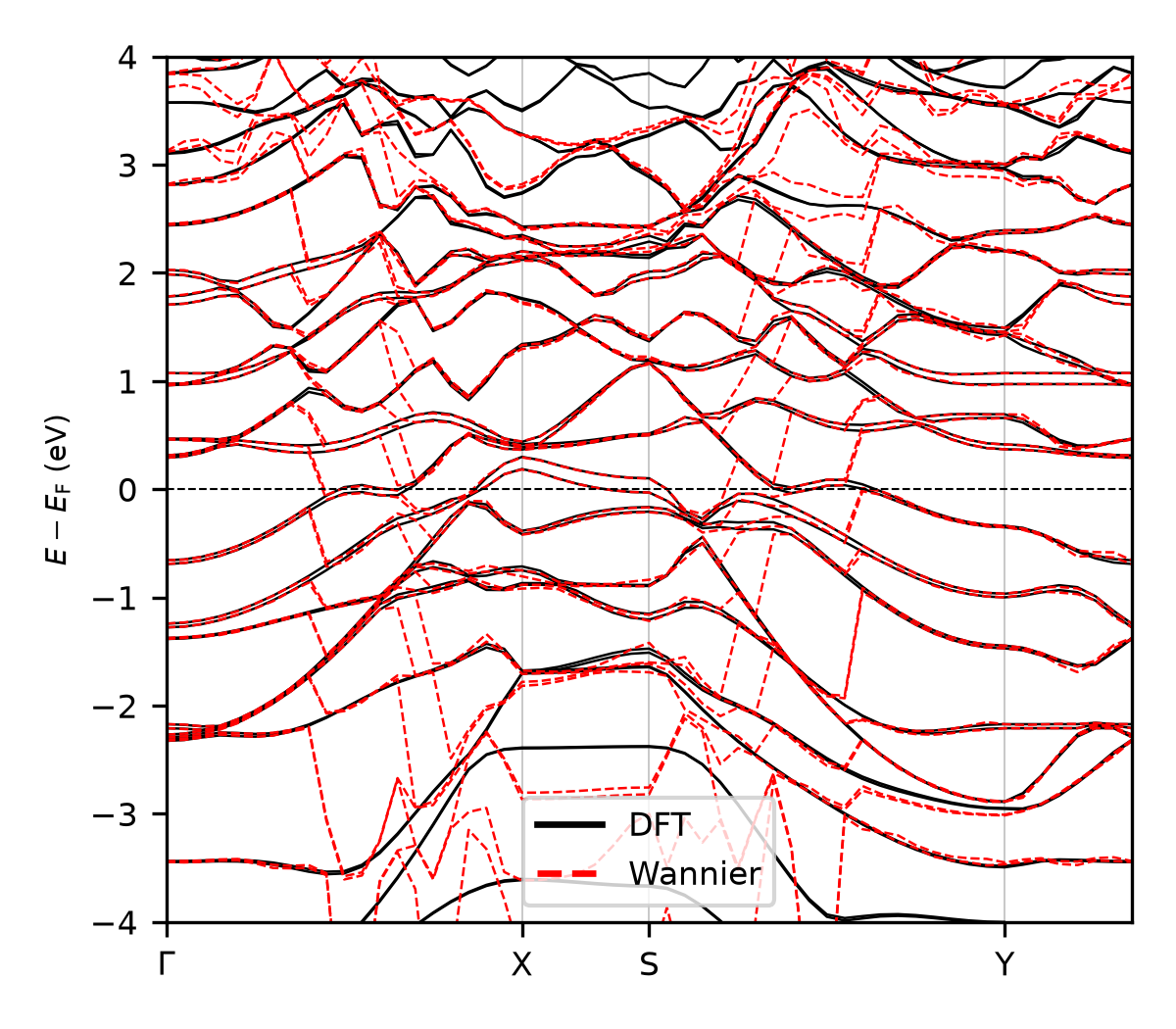}\hspace{4mm}%
  \includegraphics[width=0.40\textwidth]{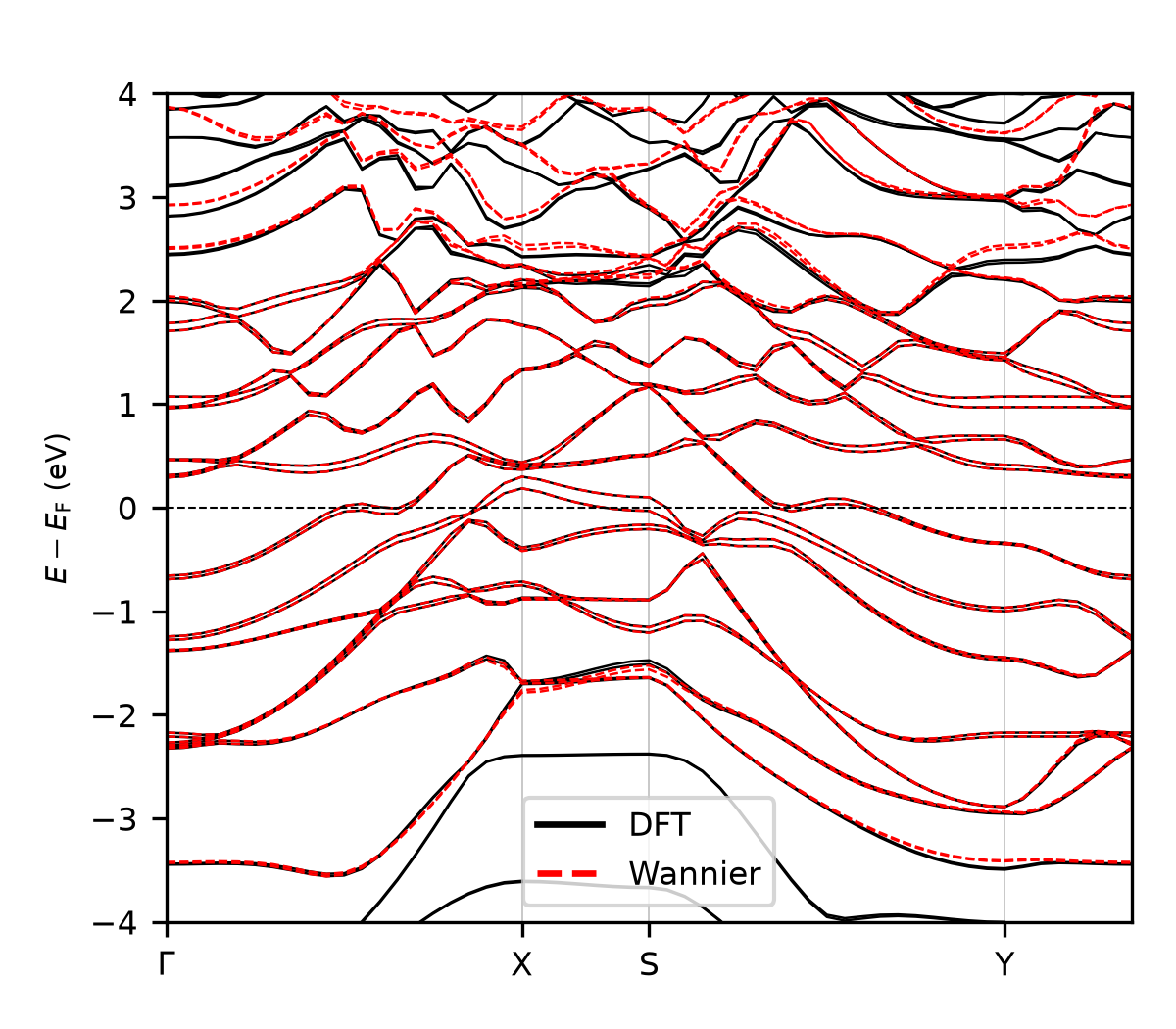}\\[-1mm]
  \makebox[0.40\textwidth]{\small (c) \MgVC{}, initial windows}\hspace{4mm}%
  \makebox[0.40\textwidth]{\small (d) \MgVC{}, after BO}
  \caption{DFT (black lines) and Wannier (red dashed lines) bands with the initial windows and after Bayesian optimization (BO) of the windows, as plotted by the workflow. (a, b) \MgTi{}: unique anchors at 39/64 and 64/64 path points. (c, d) \MgVC{}: 19/55 and 53/55.}
  \label{fig:bo}
\end{figure*}

Figure~\ref{fig:bo} compares the two optimized materials before and after BO. The initial model of \MgTi{} illustrates the limitation of visual assessment: at the scale of the plot the interpolated bands follow the DFT bands closely except for a few deviations along Y--$\Gamma$, and a quick inspection might accept it, yet only 39 of 64 path points had a unique anchor. The initial model of \MgVC{} contains spurious bands that cut across the DFT manifold. After BO, both models reproduce the DFT bands throughout the assessment interval.

\begin{figure*}[t]
  \centering
  \includegraphics[width=\textwidth]{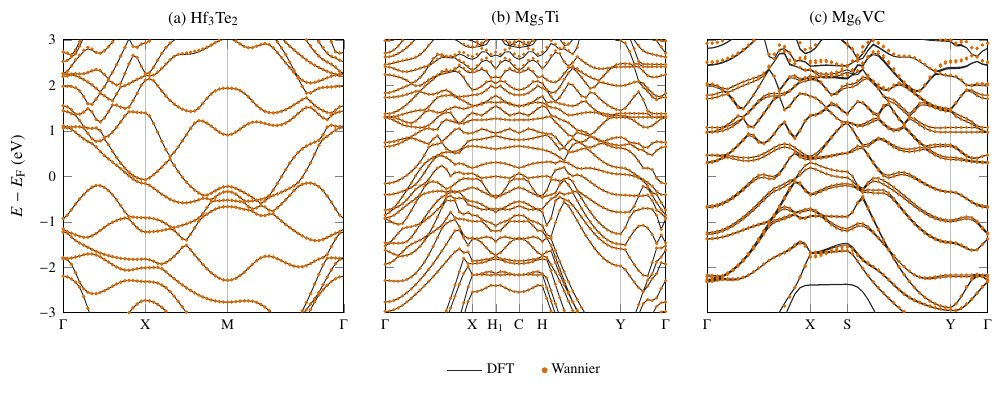}
  \caption{Final Wannier fits: DFT bands (lines) and Wannier bands (dots) of the adopted models on the common path. Energies are relative to the SCF Fermi level.}
  \label{fig:bands}
\end{figure*}

Figure~\ref{fig:bands} shows the final Wannier fits of all three materials. Around the Fermi level the interpolated bands closely follow the DFT bands; further away, beyond the frozen window, they depart from them, as expected for disentangled models.

\section{Discussion}\label{sec:discussion}

\paragraph{Deterministic scripts and an explicit gate} An agent could in principle write Wannier90 inputs itself and judge band plots visually. auto-MLWFs deliberately leaves neither task to the language model. Projections, windows, recovery steps and the acceptance decision are computed by documented rules, so two runs on the same input give the same result, and every decision can be traced in the exported record. The agent contributes what scripts cannot easily provide: it handles the dialogue with the researcher, adapts job submission to the site, and keeps the workflow moving.

\paragraph{Loss and acceptance} The window search uses two different measures on purpose. The loss of Eq.~\eqref{eq:loss} is continuous and therefore suitable for a GP surrogate, but it trades band errors against localization and can rank a spectrally deficient model highly: in the \MgTi{} search, the trial with the second-lowest loss had unique anchors at only 45 of 64 path points. LESA is discrete and not suitable as an optimization target, but it encodes the minimum spectral agreement required of an acceptable model. Using the loss to propose candidates and LESA to accept them combines the advantages of both.

\paragraph{Limitations and outlook} The current implementation supports VASP and Wannier90, and its job templates target the Slurm scheduler. The LESA thresholds are empirical, the assessment uses the same path that guides model selection, so the reported errors do not measure performance at unseen wave vectors, and the present test set of three materials demonstrates the workflow rather than establishing success rates. We plan to extend auto-MLWFs in four directions. First, an automated convergence test of the $k$ mesh used for the Wannier construction. Second, a fixed, element-specific choice of projection orbitals that replaces the per-calculation PDOS thresholds and makes the projection set reproducible across materials. Third, support for collinear spin-polarized calculations, in which the two spin channels are Wannierized separately. Fourth, a refined loss function for the window search that better reflects the acceptance criteria and thereby reduces the number of trials.

\section{Conclusions}

We have presented auto-MLWFs, an agent skill that constructs maximally localized Wannier functions from a converged VASP calculation. Deterministic scripts choose projections and initial windows, a machine-readable spectral test decides whether a model is acceptable, and Bayesian optimization of the energy windows improves models that fail. Together with a state machine that directs the agent, this enables automated, agent-assisted construction of Wannier functions that, in the cases tested here, requires only a single input from the researcher at the start.

\section*{Code and data availability}
The auto-MLWFs skill is available under the MIT license at \url{https://github.com/sqwang2/auto-mlwfs}. The data supporting the findings of this study are available from the corresponding authors upon reasonable request.

\bibliographystyle{elsarticle-num}
\bibliography{references}

\end{document}